%% file: main.tex
\documentclass[sigconf,nonacm,10pt]{acmart}


\input{commands}

\newcommand{\vet}{\textsc{XRVet}\xspace}
\newcommand{\exrpose}{\textsc{eXRpose}\xspace}
\begin{document}

\title{Toward Automated UI-Attack Vetting of WebXR Apps}

\author{Chandrika Mukherjee}
\orcid{0009-0001-1777-6492}
\affiliation{%
  \institution{Purdue University}
  \city{West Lafayette} 
  \state{Indiana} 
  \country{USA}
}
\email{cmukherj@purdue.edu}
\author{Habiba Farrukh}
\orcid{0000-0002-3582-5999}
\affiliation{%
  \institution{University of California, Irvine}
  \city{Irvine}
  \state{CA}
  \country{USA}
}
\email{habibaf@uci.edu}
\author{Z. Berkay Celik}
\orcid{0000-0001-7362-8905}
\affiliation{%
  \institution{Purdue University}
  \city{West Lafayette}
  \state{IN}
  \country{USA}
}
\email{zcelik@purdue.edu}
\renewcommand{\shortauthors}{Chandrika Mukherjee et al.}

\begin{abstract}
\input{vetting/sections/00-abstract}
\end{abstract}

\maketitle

\input{vetting/sections/01-intro}
\input{vetting/sections/02-background}
\input{vetting/sections/03-system}
\input{vetting/sections/04-results}
\input{vetting/sections/05-discussion}

\bibliographystyle{ACM-Reference-Format}
\bibliography{vetting/vetting}
\end{document}

%% file: commands.tex
\usepackage{amsthm}
\usepackage{multirow}
\theoremstyle{definition}
\makeatletter
\def\thm@space@setup{\thm@preskip=1pt
\thm@postskip=1pt}
\makeatother

\usepackage{algorithm}
\usepackage{siunitx}
\usepackage{algorithmic}

\usepackage{amsfonts}

\usepackage{enumitem}

\usepackage{subcaption}
\usepackage{pifont}
\usepackage{makecell}
\usepackage{tabularx}
\definecolor{Silver}{rgb}{0.752,0.752,0.752}

\usepackage{xspace}

\usepackage{xspace}
\usepackage{tikz}
\usepackage{array}
\usetikzlibrary{positioning,arrows.meta,calc,fit,backgrounds,shapes.geometric}

\definecolor{atk}{HTML}{E8462A}
\definecolor{tp}{HTML}{35A835}
\definecolor{pg}{HTML}{3060FF}
\definecolor{acc}{HTML}{0F7C86}

\def\ie{{i.e.},~}
\def\eg{{e.g.},~}

\usepackage{ifthen}

\newcommand{\shortsectionBf}[1]{\vspace{2pt}
\noindent {\bf #1}}

\mathchardef\mhyphen="2D

\makeatletter
\def\thickhline{%
  \noalign{\ifnum0=`}\fi\hrule \@height \thickarrayrulewidth \futurelet
   \reserved@a\@xthickhline}
\def\@xthickhline{\ifx\reserved@a\thickhline
               \vskip\doublerulesep
               \vskip-\thickarrayrulewidth
             \fi
      \ifnum0=`{\fi}}
\makeatother

\newlength{\thickarrayrulewidth}
\usepackage{listings}
\usepackage{colortbl}
\definecolor{light-gray}{gray}{0.95}

\colorlet{punct}{red!60!black}
\definecolor{background}{HTML}{EEEEEE}
\definecolor{delim}{RGB}{20,105,176}
\colorlet{numb}{magenta!60!black}

\lstdefinelanguage{json}{
    basicstyle=\footnotesize\ttfamily,
    numbers=left,
    numberstyle=\scriptsize,
    stepnumber=1,
    numbersep=2pt,
    showstringspaces=false,
    breaklines=true,
    frame=lines,
    xleftmargin=1em,
    backgroundcolor=\color{background},
    literate=
     *{0}{{{\color{numb}0}}}{1}
      {1}{{{\color{numb}1}}}{1}
      {2}{{{\color{numb}2}}}{1}
      {3}{{{\color{numb}3}}}{1}
      {4}{{{\color{numb}4}}}{1}
      {5}{{{\color{numb}5}}}{1}
      {6}{{{\color{numb}6}}}{1}
      {7}{{{\color{numb}7}}}{1}
      {8}{{{\color{numb}8}}}{1}
      {9}{{{\color{numb}9}}}{1}
      {:}{{{\color{punct}{:}}}}{1}
      {,}{{{\color{punct}{,}}}}{1}
      {\{}{{{\color{delim}{\{}}}}{1}
      {\}}{{{\color{delim}{\}}}}}{1}
      {[}{{{\color{delim}{[}}}}{1}
      {]}{{{\color{delim}{]}}}}{1},
}

\newcommand{\WXR}{{WebXR}\xspace}

\usepackage{soul}

\sethlcolor{gray!17}

\newcommand{\policy}[1]{$\mathit{P_{#1}}$}

\lstdefinelanguage{JavaScript}{
  keywords={function, const, let, var, if, else, for, return, new, this, true, false, null},
  sensitive=true,
  morecomment=[l]{//},
  morecomment=[s]{/*}{*/},
  morestring=[b]',
  morestring=[b]"
}

%% file: vetting/sections/00-abstract.tex
WebXR lets users interact with immersive 3D environments through the browsers of their
head-mounted displays.
These environments rely on UI properties such as transparency and object overlap to create
realistic immersive experiences.
Recent work shows that adversaries can exploit these properties to intercept or forge user input,
causing harm such as data theft and financial loss without the user's knowledge.
Prior work also detects these attacks at runtime, but only after a user has encountered one.
We propose \textsc{XRVet}, an automated pipeline that vets WebXR applications for UI attacks before they
reach users.
\textsc{XRVet} runs the application with an emulated headset, explores it without knowledge of any attack,
and reuses runtime detection policies as offline test oracles.
It reports a violation only if replaying the actions that caused it reproduces it.
We evaluate \vet on an open-source \WXR game with three UI attacks from prior work.
Its systematic sweep reaches every attack in every run, including one held out during development, and detects every violation without human involvement.

%% file: vetting/sections/01-intro.tex
\section{Introduction}
\label{sec:intro}
\WXR brings immersive applications to the browsers of extended reality (XR) headsets such as Meta
Quest~3 and Apple Vision Pro.
A \WXR page renders into a single HTML \texttt{<canvas>} element, so third-party content shares one 3D
scene with the application's own objects, and ad platforms such as Zesty~\cite{zesty_sdk} and
heyVR~\cite{heyvr_sdk} provide SDKs that place ads directly inside that scene.
Within this shared scene, recent work~\cite{mukherjee2025shadowed, cheng2024ar, lee2021adcube}
shows that \WXR UI properties, such as transparency, object overlap, and programmatic input, enable
UI attacks.
For example, a nearly transparent third-party ad in front of an application button receives the
click the user intended for the button, and an application can dispatch clicks on ads that the
user never sees.
Such attacks lead to financial loss, data theft, and malware downloads for end users and stakeholders.

To protect users, recent work~\cite{mukherjee2026ccs} detects these attacks at runtime.
It identifies the unintended interaction patterns that each attack causes, such as a click that
reaches an object the user cannot see, and expresses them as signal temporal logic (STL) policies.
It then instruments a \WXR application, logs its UI events, and checks them against these policies,
alerting the user when a policy is violated.
However, a runtime monitor detects an attack only after a user runs the application and reaches the
attack's state.
By then, the harm may be impossible to undo, for example when a hijacked click confirms a purchase
or grants a permission that the user never intended.
When stopping the application is not an option, the user must instead decide how to respond to
each alert, which burdens users who cannot judge the risk.
Such attacks should therefore be found before an application reaches users.

Automated analysis without a human user is common in other domains.
Crawlers detect clickjacking on the 2D web~\cite{balduzzi2010clickids}, and automated exploration
finds functional bugs~\cite{wang2023vrguide, vrexplorer} and privacy leaks~\cite{kim2025autovr} in
VR applications.
However, these VR tools trigger interactions from inside the engine, bypassing the ray-casting path
that most UI attacks exploit, so they cannot observe these attacks.
Static analysis has been proposed for immersive attacks in native XR
applications~\cite{karakaya2025static}, but UI attacks depend on runtime state, such as an object's opacity and rendering order at the moment of a click~\cite{mukherjee2026ccs}.
Finding these attacks thus requires running the application, delivering input through the headset
as a user would, reaching attack states without knowing which attack the application contains, and
confirming each finding.

In this paper, we propose \vet, an automated pipeline that vets \WXR applications for UI attacks
before they reach users.
\vet runs the application in a headless browser with an emulated headset, so every input passes
through the application's own input handling, as it would for a real user.
An attack-agnostic explorer drives the application using only generic scene properties, and \vet
checks the recorded logs against the runtime policies of prior work~\cite{mukherjee2026ccs},
reporting a violation only if replay reproduces it.
To our knowledge, \vet is the first system that finds \WXR UI attacks before release by
automatically running applications against runtime detection policies.

We evaluate \vet on an open-source \WXR game from prior work~\cite{lee2021adcube,
mukherjee2025shadowed, mukherjee2026ccs} with three UI attacks, Denial-of-Service
(DoS)~\cite{cheng2024ar}, Visual Overlapping (VO), and Sequential Rendering
(SR)~\cite{mukherjee2025shadowed}, one of which was held out while we developed \vet.
The explorer's sweep reaches every attack in every run, and \vet detects every resulting violation
and confirms it by replay, without human involvement.

These results suggest that a policy written once to detect a UI attack at runtime can also find
that attack automatically before the application reaches users.
They are also an early step toward measuring how widespread UI attacks are among deployed \WXR
applications.

%% file: vetting/sections/02-background.tex
\section{Background and Related Work}
\label{sec:background}

\shortsectionBf{\WXR and UI Attacks.}
The \WXR Device API~\cite{webxr} gives a web page the headset's pose, its input sources, and their
input events, such as a select event when the user presses a controller trigger.
\WXR applications are built with frameworks such as three.js~\cite{threejs_docs} and A-Frame~\cite{aframe}, which render the 3D scene with WebGL into a single HTML \texttt{<canvas>} element.
The scene is a graph of objects, and every script on the page, including third-party ad SDKs~\cite{zesty_sdk, heyvr_sdk}, can
add objects to it and change their properties.

When the user selects, the framework casts a ray from the input source into the scene and
typically delivers the click to the nearest object along the ray that accepts clicks, regardless
of that object's visibility or opacity.
A gaze cursor, which follows the head, clicks after the user dwells on an object for a fixed time.
What the user sees is decided separately by rendering, where opaque objects are drawn first and
transparent objects back to front, with depth and render order deciding each
pixel~\cite{threejs_docs}.

Prior work has demonstrated UI attacks in \WXR~\cite{cheng2024ar, lee2021adcube,
mukherjee2025shadowed}.
Click-based UI attacks exploit the gap between what receives the click and what the user sees.
In Denial-of-Service (DoS)~\cite{cheng2024ar}, a nearly transparent third-party ad covers an
interactive object, so the object is seen but the transparent ad receives the click.
In Visual Overlapping (VO)~\cite{mukherjee2025shadowed}, an unclickable first-party object hides a
third-party ad, so the user sees the object but the ad receives the click and forwards a synthetic
click to the object, so the application still responds.
In Sequential Rendering (SR)~\cite{mukherjee2025shadowed}, a nearly transparent, unclickable
first-party cover is rendered first, so a third-party ad (an image, video, or text) loaded later
behind it is not drawn.
The user sees the first-party button behind the ad and clicks it, but the ad is the first clickable
object on the ray, so it receives the click and forwards a synthetic click to the button.

\shortsectionBf{Runtime Detection Policies.}
Defenses against UI attacks on the 2D web, such as frame isolation, protect frame boundaries, but
\WXR attacks arise from how 3D objects overlap, hide, and receive input inside one
scene~\cite{mukherjee2026ccs}.
Existing XR defenses rely on sandboxing under a trusted developer
configuration~\cite{lee2021adcube}, support only post-hoc investigation~\cite{realitycheck}, or
cover a limited set of UI properties~\cite{liu2025hunting}, and static
analysis~\cite{karakaya2025static} cannot capture properties that change at runtime.
We build on \exrpose~\cite{mukherjee2026ccs}, which detects \WXR UI attacks at runtime by checking
UI events against formal policies.
It derives these policies from the unintended interactions that each attack causes.

For example, in DoS the user intends to click a visible object, but a nearly transparent object in
front of it receives the click, so its policy flags any click on a nearly transparent object with a
visible object of another party behind it.
To check these policies, \exrpose instruments a \WXR application and logs UI events, such as
clicks, with the properties that an attack must change, \eg the clicked object's opacity and the
objects behind it along the ray.
\exrpose defines 15 signal temporal logic (STL) policies and checks only the relevant ones at each
event, \eg seven at a click.
We use the four policies that these attacks violate.

\policy{1} forbids a click on a nearly transparent object that has a visible object of another
party behind it (DoS).
\policy{2} forbids a click whose cursor is missing or was created by a different origin, or whose
target is not the first object on the cursor's ray (VO and SR).
\policy{5} forbids a click that lands on a third-party object while a visible first-party object is
in front of it (VO).
\policy{8} forbids placing a third-party media object behind a nearly transparent, unclickable first-party object that was loaded before it, which makes the media object invisible (SR).

\shortsectionBf{Automated Testing.}
VRTest~\cite{wang2022vrtest}, VRGuide~\cite{wang2023vrguide}, and VRExplorer~\cite{vrexplorer}
explore VR scenes to cover interactable objects and find functional bugs, AutoVR~\cite{kim2025autovr}
explores VR applications to find sensitive data flows, and OVRseen~\cite{trimananda2022ovrseen}
audits their network traffic.
Crawlers and GUI testers explore web and mobile
applications~\cite{mesbah2012crawljax, li2017droidbot, choudhary2015monkey}, and language models
guide GUI testing of mobile applications~\cite{liu2024gptdroid, llmdroid2025}.
On the 2D web, ClickIDS crawls pages and clicks their elements to detect
clickjacking~\cite{balduzzi2010clickids}.
These tools target functional or privacy oracles or the 2D web, and none targets UI attacks in
\WXR.

\section{Motivation and Threat Model}
\label{sec:motivation}
Runtime detection~\cite{mukherjee2026ccs} alerts a user only after the attack has happened.
Its policies, however, describe how each attack appears in the application's behavior, so they
could also find attacks before release.
To do so, someone must interact with the application until each attack occurs.
A human tester cannot do this systematically, since it means trying every input on every object
in every state of the application.
We therefore need an automated tester that interacts with the application as a user would and uses
the policies as oracles.

Such a tester must deliver input through the headset's input path, since UI attacks exploit how the
framework casts rays and delivers clicks.
Existing VR testers instead control the camera and trigger interactions from inside the
engine~\cite{wang2022vrtest, vrexplorer, kim2025autovr}, so an attack cannot intercept their clicks
even when they reach the attacked object.
The tester must also reach the states where attacks appear without knowing which attack, if any,
the application contains, so it can rely only on generic scene properties and must leave the
decision of what is an attack to the policies.
These states may arise only after a sequence of interactions, outside the user's view, or after
some time.
Finally, because applications make random choices and depend on timing, a violation seen once may
not recur, so the tester must confirm each violation by reproducing it.

\shortsectionBf{Threat Model.}
Consistent with prior work~\cite{cheng2024ar, mukherjee2025shadowed, mukherjee2026ccs,
lee2021adcube}, the adversary is a malicious developer or a malicious third party, such as an ad
SDK, that manipulates JavaScript-accessible properties of objects in the \WXR scene.
The vetting is performed by a non-adversarial party that has the application before its
users do, such as an ad network vetting a publisher's application, a platform vetting the
applications it lists, or a developer vetting a third-party SDK.
We assume the adversary does not detect and evade the analysis environment, and we discuss this
assumption in Section~\ref{sec:discussion}.

%% file: vetting/sections/03-system.tex
\section{\vet Design}
\label{sec:system}

\input{vetting/figures/pipeline}
To meet the requirements of Section~\ref{sec:motivation}, \vet takes a \WXR application and reports
policy violations, each with the actions that reproduce it, in the five steps of
Figure~\ref{fig:vet-pipeline}.
It instruments the application with the \exrpose{}~\cite{mukherjee2026ccs} UI-event capturer (1) and runs
it in a headless browser with an emulated headset (2), through which an attack-agnostic explorer
drives it (3).
After the run, \vet checks the log against runtime policies (4) and replays each policy's first
violation three times, reporting it only if all replays reproduce it (5).

\shortsectionBf{Emulated Headset.}
To deliver input through the headset's input path, \vet runs the application in a headless browser
controlled by a browser automation tool, and replaces the browser's \WXR runtime with a software
emulation of a headset and two controllers whose poses and buttons \vet sets directly.
The emulation is installed before any page script runs, and \vet enters the immersive session
through the framework's Enter-VR button, as a user would.
Within the session, every input is a change to the emulated device, \ie a head pose, a controller
pose, or a trigger press, and the application's own cursor and controller components turn it into
hover and click events.
A gaze click results from holding the head pose longer than the cursor's dwell time.
At the end of a run, \vet exits the immersive session, which makes the capturer write its log.

\shortsectionBf{Attack-Agnostic Explorer.}
An explorer that reads attack code or the log could find attacks by design rather than by
exploration.
The explorer therefore observes only the poses of the emulated devices and a fixed set of generic
properties for each object, namely its tag, element id, position, size, orientation, visibility,
opacity, geometry, and whether a cursor can hit it, and it uses the id only to track an object
across observations.
It never sees which party created an object, the attack code, the log, or the policies, and \vet
rejects any observation outside this set.

The explorer has three levels, each adding new actions to the previous one, so we can measure what
each level contributes.
L0 is a random baseline, as in monkey testing of mobile applications~\cite{choudhary2015monkey}, and issues random head poses, controller rays, trigger presses, and gaze dwells, like a user who tries inputs without a plan.
L1 adapts systematic GUI exploration from the web and mobile~\cite{mesbah2012crawljax,
li2017droidbot} and VR~\cite{wang2022vrtest}, which acts on each interactable element and
re-observes the interface for new ones.
It sweeps, in the order they appear in the scene graph, every object that a cursor can hit and
every rendered object, since a user also aims at objects that do not respond to clicks.
For each object, the explorer looks at it and clicks it at three different spots, since one spot may
miss the object or be covered by another, and then dwells the gaze on it, four actions in total.
It clicks only if the object lies within 50$^\circ$ of the head's forward direction, since a user
points at what they see.

L1 observes the scene again after every action and sweeps new or reappearing objects first, so it
moves through the application's states as interactions make new objects, such as menus or buttons,
appear.
Each run has a fixed time budget, and within it L1 tries each of its interactions on every object
it observes in every state it reaches.
With L1 enabled, 15\% of the actions, a small share, remain random L0 actions, which hit objects
from other angles, repeat actions, and act at other times, so the explorer also reaches states that
the sweep's fixed order would skip.

L2 adds actions specific to XR, like a user who looks around and pauses, since states can depend on
where the user looks and on time.
Its actions rotate among turning the head through a full circle with pauses, as VR testers move the camera to bring objects into view~\cite{wang2022vrtest}, waiting, and exiting and re-entering the immersive session, the XR counterpart of the lifecycle events injected in mobile testing~\cite{adamsen2015thor}.
During the sweep, every 15th action is an L2 action, which is about once every four objects, so
that these states are tried throughout the sweep rather than only after it.
Once L1 has no object left to sweep, half of the actions are L2 actions and the rest are random.

\shortsectionBf{Offline Policy Check and Replay.}
Runtime policies decide on recorded events, so they can judge any log, whether a person or an
automated explorer produced the interactions.
\vet checks every log with the same STL verifiers used at runtime~\cite{mukherjee2026ccs,
psytaliro}, without changing them.
To confirm each violation, \vet records every action with its time so that it can replay them.
Applications make random choices, such as where a target appears, so \vet seeds the page's random
number generator before any page script runs, which makes the application repeat the same choices
during replay.
For each violated policy, it replays the actions up to the policy's first violation, the shortest
sequence that shows it, three times, each time from a fresh page with the same seed.
Seeding removes randomness but not timing, so, as with flaky tests~\cite{luo2014flaky}, \vet
reports the violation only if all three replays violate the policy again.
The report gives the violated policy, the time of its first violation, and the action sequence
that reproduces it.

\shortsectionBf{Generality.}
\vet needs no application-specific knowledge, since the explorer relies only on what the framework
exposes, namely the scene graph, the cursor and controller components, and the Enter-VR button,
and the policy check relies only on the capturer's log format.
Supporting another framework requires an adapter for these, provided that the capturer supports it.

%% file: vetting/figures/pipeline.tex
\begin{figure}[t]
\centering
\begin{tikzpicture}[
  font=\scriptsize,
  box/.style={draw, rounded corners=1.5pt, align=center, inner sep=2pt, minimum height=7.5mm,
    text width=17mm},
  src/.style={box, fill=gray!6},
  app/.style={box, fill=gray!18},
  emu/.style={box, fill=orange!14},
  chk/.style={box, fill=teal!13},
  lvl/.style={draw, rounded corners=1pt, fill=white, font=\tiny, align=left, text width=23mm,
    inner sep=1.4pt},
  num/.style={circle, draw=black, fill=black, text=white, font=\tiny\bfseries, inner sep=0pt,
    minimum size=3.3mm},
  arr/.style={-{Stealth[length=1.5mm]}, thin},
  lab/.style={font=\tiny, inner sep=1pt},
  region/.style={draw, rounded corners=3pt, dashed, inner sep=3pt}]
\node[font=\scriptsize] (ttl) at (1.25,0.55) {Explorer};
\node[lvl, below=0.4mm of ttl] (l0) {\textbf{L0} random input};
\node[lvl, below=0.6mm of l0] (l1) {\textbf{L1} L0 + sweep};
\node[lvl, below=0.6mm of l1] (l2) {\textbf{L2} L1 + turn head, wait};
\begin{pgfonlayer}{background}
\node[draw, rounded corners=1.5pt, fill=blue!9, inner sep=1.5pt, fit=(ttl)(l0)(l1)(l2)] (exp) {};
\end{pgfonlayer}
\node[emu] (emu) at (4.25,0) {Emulated headset\\pose, trigger,\\gaze};
\node[app] (app) at (6.75,0) {Instrumented\\\WXR{} application};
\coordinate (brbot) at (4.10,-1.15);
\node[region, fit=(exp)(emu)(app)(brbot)] (br) {};
\node[font=\scriptsize\itshape, inner sep=1pt, anchor=south west] at ($(br.north west)+(4.5mm,0)$)
  {Headless browser};
\draw[arr] (exp.east |- emu) -- node[lab, above]{actions} (emu);
\draw[arr] (emu) -- node[lab, above]{input} (app);
\draw[arr] (app.south) to[bend left=18] node[lab, above, pos=0.62]{scene properties} (exp.south);
\node[src] (wapp) at (4.75,1.95) {\WXR{}\\application};
\node[src] (cap) at (7.05,1.95) {\exrpose{}\\UI-event capturer};
\draw[arr] (wapp.south) .. controls +(0,-0.5) and +(-0.3,0.45) .. node[lab, left, pos=0.2]{instrument}
  (app.north west);
\draw[arr] (cap.south) -- (cap.south |- app.north);
\node[chk, text width=15mm] (pc) at (6.85,-2.55) {Policy check\\STL verifiers};
\node[chk, text width=15mm] (rp) at (4.05,-2.55) {Replay to first\\violation, $3\times$};
\node[box, fill=white] (rep) at (1.25,-2.55) {Report\\policy, actions};
\draw[arr] (app.east) -- ++(1.5mm,0) |- node[lab, right, pos=0.25]{log} (pc.east);
\draw[arr] (pc) -- node[lab, below]{violations} (rp);
\draw[arr] (rp) -- node[lab, below]{3 of 3} (rep);
\node[num] at (cap.north west) {1};
\node[num] at (emu.north west) {2};
\node[num] at (exp.north west) {3};
\node[num] at (pc.north west) {4};
\node[num] at (rp.north west) {5};
\end{tikzpicture}
\caption{Overview of \vet's architecture.}
\label{fig:vet-pipeline}
\end{figure}
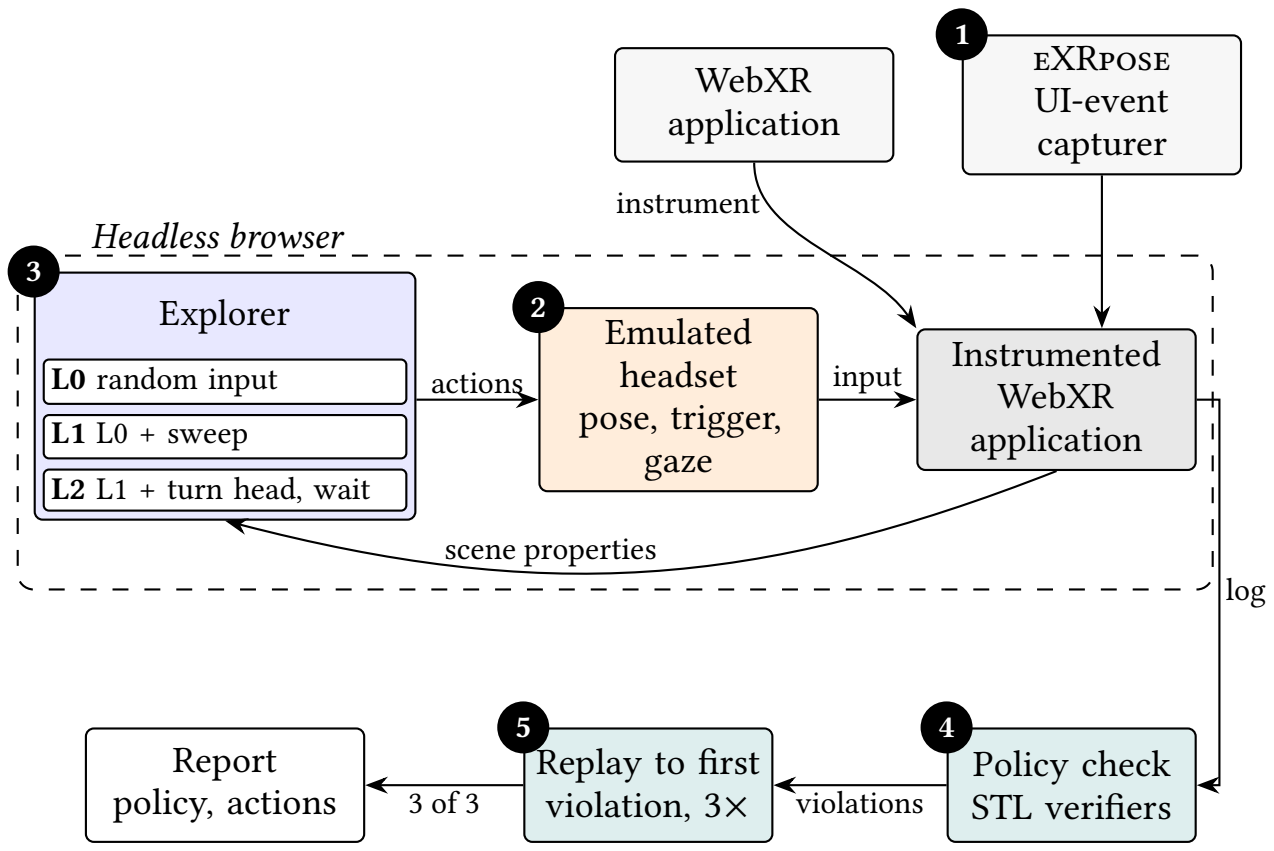

%% file: vetting/sections/04-results.tex
\section{Setup}
\input{vetting/figures/screens}
\shortsectionBf{Implementation and Applications.}
We implemented \vet with Playwright~\cite{playwright}, which automates headless Chromium with
software rendering, and Meta's Immersive Web Emulation Runtime (IWER)~\cite{iwer}, which emulates a
Meta Quest~3 headset with two Touch Plus controllers.
We reuse the \exrpose{} capturer and its PSY-TaLiRo verifiers~\cite{mukherjee2026ccs, psytaliro}
unmodified and check policies \policy{1}, \policy{2}, \policy{5}, and \policy{8} on every run.
In our applications, the attack code runs as part of the application's own scripts rather than
from a separate third-party origin, so each object's party is marked by an attribute that the
application or attack code sets.
In deployed applications, the party can instead be derived from the origin of the script that
creates an object, \eg from the call stack at creation time.

We use the gaming application of prior work~\cite{lee2021adcube, mukherjee2025shadowed,
mukherjee2026ccs}, which represents a common XR use case and is built with A-Frame~\cite{aframe}.
The user starts a round from a menu, locates and clicks targets that appear at random positions to
earn points, and restarts from a menu, through either gaze or controller input, so the application
combines several interactive 3D objects, time-dependent state, and both input types, which lets us
evaluate the feasibility of our approach.
We first derived a small demo application from it, reducing it to four targets and a 20\,s round
while keeping its start button, restart button, and attack code verbatim.

We developed the explorer on the demo application with DoS, VO, and an attack-free base version,
then froze all code and ran it unchanged on the full game application, which has 20 targets, a
60\,s round, and a 3D environment model.
After the freeze, we added SR to the game as a held-out attack.
Each version runs with each explorer configuration (L0, L0--L1, and L0--L2) and three seeds, for
5\,min on the demo application and 10\,min on the game, which gives nine runs per version.
Figure~\ref{fig:screens} shows DoS and VO in the game, with the DoS blocker drawn opaque for
visibility, while the attack uses an opacity of 0.01--0.11.

\shortsectionBf{Ground Truth.}
Ground truth comes from the attacks themselves.
Each attack logs its own actions separately from the capturer, \eg each click it intercepts or
forwards and, for SR, the moment it places its ad.
Using a script from prior work~\cite{mukherjee2026ccs}, we pair each logged attack action with the
capturer event it caused, by matching their timestamps, and compare the resulting violations
with \vet's detections.
An instance is a violation of a policy if that event meets the policy's condition, \eg a DoS click
on a blocker with an opacity of at most 0.1 violates \policy{1}, while the attack's blockers with an
opacity of 0.11 do not, by design.
The explorer never sees this ground truth, and replay covers only the policies that each attack is
expected to violate.

\section{Results}
\label{sec:results}

\begin{table}[t]
  \caption{Violations caused and detected per explorer configuration, over three seeds.}
  \label{tab:vet-results}
  \footnotesize\setlength{\tabcolsep}{2pt}
  \begin{tabular}{@{}llcccccc@{}}
    \toprule
    & & \multicolumn{2}{c}{Random (L0)} & \multicolumn{2}{c}{+ Sweep (L1)} & \multicolumn{2}{c}{+ Turn/wait (L2)} \\
    \cmidrule(lr){3-4}\cmidrule(lr){5-6}\cmidrule(l){7-8}
    Attack & Policy & Runs & Violations & Runs & Violations & Runs & Violations \\
    \midrule
    \multicolumn{8}{@{}l}{\emph{Demo application}} \\
    DoS & \policy{1}  & 1/3 & 1/1   & 3/3 & 325/325 & 3/3 & 167/167 \\
    VO  & \policy{2}  & 1/3 & 1/1   & 3/3 & 36/36   & 3/3 & 34/34 \\
        & \policy{5}  & 0/3 & --    & 3/3 & 35/35   & 3/3 & 33/33$^{*}$ \\
    Base & all & \multicolumn{2}{c}{0} & \multicolumn{2}{c}{0} & \multicolumn{2}{c}{0} \\
    \midrule
    \multicolumn{8}{@{}l}{\emph{Game application}} \\
    DoS & \policy{1}  & 0/3 & --    & 3/3 & 457/457 & 3/3 & 282/282$^{*}$ \\
    VO  & \policy{2}  & 1/3 & 1/1   & 3/3 & 24/24   & 3/3 & 24/24 \\
        & \policy{5}  & 1/3 & 1/1   & 3/3 & 23/23   & 3/3 & 23/23 \\
    SR$^{\dagger}$ & \policy{8} & 1/3 & 1/1 & 3/3 & 24/24 & 3/3 & 24/24 \\
        & \policy{2}  & 1/3 & 1/1   & 3/3 & 24/24   & 3/3 & 24/24 \\
    Base & all & \multicolumn{2}{c}{0} & \multicolumn{2}{c}{0} & \multicolumn{2}{c}{0} \\
    \bottomrule
  \end{tabular}
\end{table}

\shortsectionBf{Every Violation That Occurs Is Detected.}
On both applications, \vet detected every violation that the explorer caused, with no unmatched
detection (Table~\ref{tab:vet-results}).
In the table, the Runs column gives the number of runs in which the explorer caused the policy's
violation at least once, and the Violations column gives detected over occurred violations, summed
over the three runs and counted before replay.
A fixed script that deliberately triggers each attack confirmed that \vet detects DoS, VO, and SR
whenever they occur, so any attack missing from a run was not reached by the explorer.
No policy fired in the 18 runs on the base versions, so \vet raised no false alarms, although
without third-party content, only \policy{2} could have fired there.

Replay confirmed the violations of every run except two (marked $*$), one demo VO run and one game
DoS run with L2, where the violation depended on a timing difference of less than a second, such as
a click that arrived just before its target disappeared.
Replay keeps such violations out of the report, and both attacks were still reported from the other
runs.
The only other detection was one genuine \policy{2} violation on DoS in the game, a gaze click that reached a DoS blocker after the head had turned away from it during the dwell.

\shortsectionBf{The Sweep Reaches Every Attack.}
With the sweep (L1 and L2), the explorer caused every attack in all three runs on both applications,
while random input (L0) caused each attack in at most one run (Table~\ref{tab:vet-results}).
Random input rarely clicked the start button, which is needed to reach every attack state.
In one demo VO run, a random ray hit the partially visible ad directly, with no button in front of
it, so the ad's forwarded synthetic click violated \policy{2}, but \policy{5}, which requires a
visible object in front of the ad, did not occur.
On the game, the sweep reached the attacks about as quickly as two authors of prior work who played
it by hand~\cite{mukherjee2026ccs}.
Measured from the start of the round, it caused DoS within 4.0--5.5\,s, inside the authors' range of 1.2--14.1\,s, and VO within 61.8--63.1\,s, just after the 60\,s round ended, matching the authors'
\mbox{61.3--64.3\,s}, except in one run whose first click hit the uncovered part of the ad, so VO occurred
only after the second round.
Including replays, a run took at most 45\,min, and all 63 runs took 12.5\,h on a single machine
without a GPU.

\shortsectionBf{The Frozen Explorer Reaches a Held-Out Attack.}
Random input started the game in only one of three runs and caused SR only there.
With the sweep, the frozen explorer caused both of SR's violations (marked $\dagger$ in
Table~\ref{tab:vet-results}) in all three runs, \policy{8} when the first round ended and
\policy{2} a few seconds later, as the authors did.
It reached \policy{2} because the sweep also clicks rendered objects that do not respond to clicks,
and the cover, which appears when the round ends, was swept first as a new object, so its click
passed through the cover to the ad, which forwarded a synthetic click to the restart button.
Across all seven runs in which SR occurred, all 42 replays, three per violated policy, reproduced
their violation.

%% file: vetting/figures/screens.tex
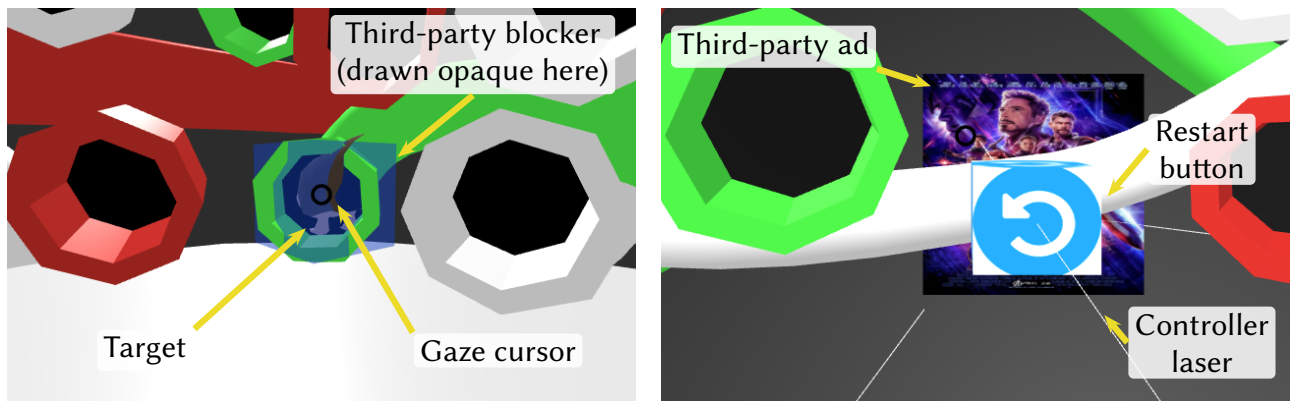
\begin{figure}[t]
\centering
\tikzset{lab/.style={font=\tiny\sffamily, fill=white, fill opacity=0.85, text opacity=1,
  rounded corners=1pt, inner sep=1.2pt, align=center},
  pt/.style={-{Stealth[length=1.2mm]}, very thick, yellow!90!black}}
\begin{subfigure}[t]{0.49\columnwidth}
\begin{tikzpicture}
\node[anchor=south west, inner sep=0] (img) at (0,0) {\includegraphics[width=\linewidth]{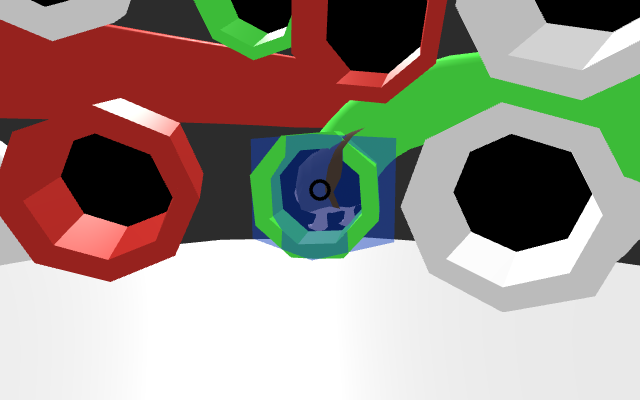}};
\begin{scope}[x={(img.south east)}, y={(img.north west)}]
  \node[lab] (b) at (0.74,0.88) {Third-party blocker\\(drawn opaque here)};
  \draw[pt] (b.south) -- (0.62,0.62);
  \node[lab] (t) at (0.22,0.13) {Target};
  \draw[pt] (t.north east) -- (0.475,0.44);
  \node[lab] (g) at (0.78,0.13) {Gaze cursor};
  \draw[pt] (g.north west) -- (0.525,0.50);
\end{scope}
\end{tikzpicture}
\caption{Denial-of-Service (DoS)}
\label{fig:screens-dos}
\end{subfigure}\hfill
\begin{subfigure}[t]{0.49\columnwidth}
\begin{tikzpicture}
\node[anchor=south west, inner sep=0] (img) at (0,0) {\includegraphics[width=\linewidth]{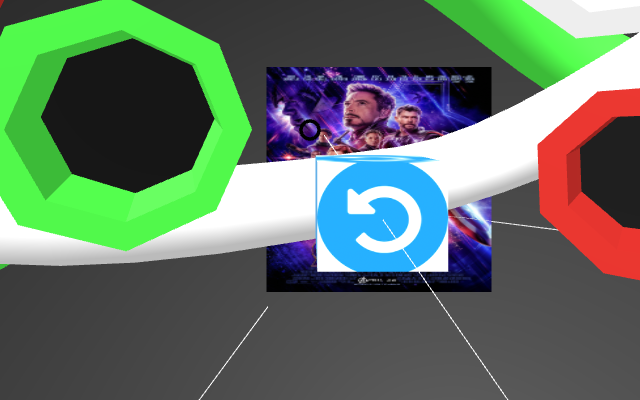}};
\begin{scope}[x={(img.south east)}, y={(img.north west)}]
  \node[lab] (a) at (0.18,0.90) {Third-party ad};
  \draw[pt] (a.south east) -- (0.43,0.80);
  \node[lab] (r) at (0.86,0.64) {Restart\\button};
  \draw[pt] (r.west) -- (0.71,0.52);
  \node[lab] (l) at (0.86,0.15) {Controller\\laser};
  \draw[pt] (l.west) -- (0.705,0.22);
\end{scope}
\end{tikzpicture}
\caption{Visual Overlapping (VO)}
\label{fig:screens-vo}
\end{subfigure}
\caption{(a) DoS and (b) VO in the game application, seen through \vet's emulated headset.}
\label{fig:screens}
\end{figure}

%% file: vetting/sections/05-discussion.tex
\section{Discussion and Future Work}
\label{sec:discussion}
\shortsectionBf{Reaching More Attack States.}
Because the explorer does not depend on the policy, adding one of the other 11 runtime policies~\cite{mukherjee2026ccs}
needs only registering its verifier.
The harder part is reaching the states these policies depend on.
The explorer offers no completeness guarantee, since it does not backtrack to earlier states, try
specific action sequences, or use inputs beyond pointing, the trigger, gaze, and head motion, so a
run without a report does not show that an application is free of attacks.
Some policies need such missing actions, such as a redirection to an auxiliary display, which
requires switching displays, or a cursor that the attacker replaces after a delay, which requires
idling longer than our waits.
Other attacks depend on the input setup, such as gaze cursor jacking~\cite{lee2021adcube}, which
targets applications without controllers and makes the real gaze cursor nearly invisible while
showing a visible decoy beside it, so the emulated user must use only the application's input
devices and aim with the visible cursor.

Many \WXR applications also have deeper states that appear only after several steps, such as the
shopping, travel, and reading applications of prior work~\cite{mukherjee2025shadowed,
mukherjee2026ccs}, where a purchase follows browsing, new 360$^\circ$ views follow teleporting, and
pages follow opening a book.
Reaching them requires completing a sequence of steps toward a goal, while the sweep tries each
object once without a goal.
\vet's design lets a language-model agent take the role of such a goal-directed explorer safely.
The agent would observe the scene properties and a screenshot, choose the next goal, such as
completing a purchase, and act through the same emulated headset.
Since the policies decide what is a violation and replay confirms each one, the agent's mistakes
can reduce coverage but cannot introduce false reports.

\shortsectionBf{False Alarms and Evasion.}
Our attack-free versions contain no third-party content, so they test only \policy{2} for false
alarms.
Deployed applications contain honest ads, which a user may click on purpose or which may briefly
leave the view, so each policy's false-alarm rate on honest content must be measured, and \vet runs
such versions without change.
Replay gives the policy designer the exact actions behind each false alarm, so \vet can also tune
thresholds, such as the opacity threshold of \policy{1}, before deployment.

Conversely, an adversary can detect vetting and stay benign, as cloaking does on the web, for
example by detecting an emulated \WXR runtime or by activating only after the vetting budget.
Vetting therefore complements, rather than replaces, runtime detection.
The emulator also follows the \WXR specification rather than a specific headset's browser, so
confirmed violations should be rechecked on a real device using each report's action sequence.

\shortsectionBf{Toward Deployed Applications.}
Our broader goal is to measure how widespread UI attacks are among \WXR applications available
today, such as open-source \WXR games and applications that embed ads through SDKs such as
Zesty~\cite{zesty_sdk} and heyVR~\cite{heyvr_sdk}.
Such applications can be instrumented in the same way as ours, and each reported violation comes
with the actions that reproduce it, so a person can confirm it without ground truth.
On deployed applications, \vet's clicks on live ads would be counted by ad networks as real user
clicks, so such a study must block ad requests and navigation away from the application to avoid
charging advertisers for clicks that no user made.